\documentclass[
]{ceurart}

\newcommand{\uvect}[2][{}]{\mathbf{\hat{#2}}\mathbf{#1}}

\usepackage{listings}
\begin{document}

\copyrightyear{2026}
\copyrightclause{Copyright for this paper by its authors.
  Use permitted under Creative Commons License Attribution 4.0
  International (CC BY 4.0).}

\conference{ITADATA-WS 2026: The 5$^{th}$ Italian Conference on Big Data and Data Science – Workshops, November 10–12, 2026, Bari, Italy}

\title{Arc-Based Global Astrometry and HPC: Context, Motivations, and the Parallel Implementations Issues}


\author[1]{Alberto Vecchiato}[%
orcid=0000-0003-1399-5556,
email=alberto.vecchiato@inaf.it,
]
\cormark[1]
\address[1]{INAF - Astrophysical Observatory of Turin,
  via Osservatorio 20, Pino Torinese (TO), Italy}

\author[2]{Valentina Cesare}[%
orcid=0000-0003-1119-4237,
email=valentina.cesare@inaf.it,
]
\address[2]{INAF -  Medicina Radio Astronomical Station (IRA),
  Via Piero Gobetti, 101, Bologna (BO), Italy}

\author[1]{Beatrice Bucciarelli}[%
orcid=0000-0002-5303-0268,
email=beatrice.bucciarelli@inaf.it,
]

\author[1]{Mario G. Lattanzi}[%
orcid=0000-0003-0429-7748,
email=mario.lattanzi@inaf.it,
]

\cortext[1]{Corresponding author.}

\begin{abstract}
  One of the main goals of global astrometry is to provide an absolute (inertial) reference frame for astronomical use. In technical jargon, such a reference frame is the ``materialization'' of a corresponding reference system, obtained by attributing spatial coordinates and proper motions to light sources in the sky. The current approach is based on a scanning measurement technique that ultimately requires solving a large, sparse, and overdetermined system of linear equations. Since these measurements are relative to the satellite's reference frame, the unknowns of the system necessarily include the satellite's attitude with respect to the target absolute reference frame. An alternative arc-based astrometric model and measurement approach could avoid these nuisance parameters but introduces new challenges for implementing a parallel version of the solution algorithm.
\end{abstract}


\maketitle

\section{Introduction}

The advent of space-based astrometry, first with Hipparcos and now with the Gaia mission, has revolutionized global and absolute astrometric data reduction techniques. In particular, the orders-of-magnitude increase in data volume has brought global sphere reconstruction to the forefront of parallel high-performance computing (HPC) applications. The continuous scanning measurement technique introduced by Hipparcos and adopted by Gaia naturally led to a formulation of global astrometric sphere reconstruction based on measurements relative to the satellite’s reference frame. This requires including the satellite’s attitude among the unknowns of the problem \cite{2018A&A...620A..40V}.

Such an approach to sphere reconstruction is sub-optimal due to two significant drawbacks. First, because the primary interest lies strictly in astrometric unknowns, part of the available information is spent estimating ``nuisance'' parameters. Second, potentially significant correlations exist between the attitude parameters and both the astrometric and calibration parameters \cite{Vecchiato_Gaia_AVU-GSR_ITADATA_2024_2025,Cesare_Covariances_ITADATA_2024_2025}.

An arc-based sphere reconstruction is, by definition, independent of the satellite's attitude, allowing it to address both of these issues. Although it presents its own challenges, it can offer a novel and beneficial approach to the astrometric problem, with potential applications extending into engineering and information technology.


\section{The (classical) model of the observable}

Although at the accuracies needed by modern astrometry the measurement should be modeled in a fully relativistic way, a simplified overview within a classical framework will be sufficient to show the concepts underlying the difference between the current and the arc-based models.

\begin{figure}
    \centering
    \includegraphics[width=\linewidth-80pt]{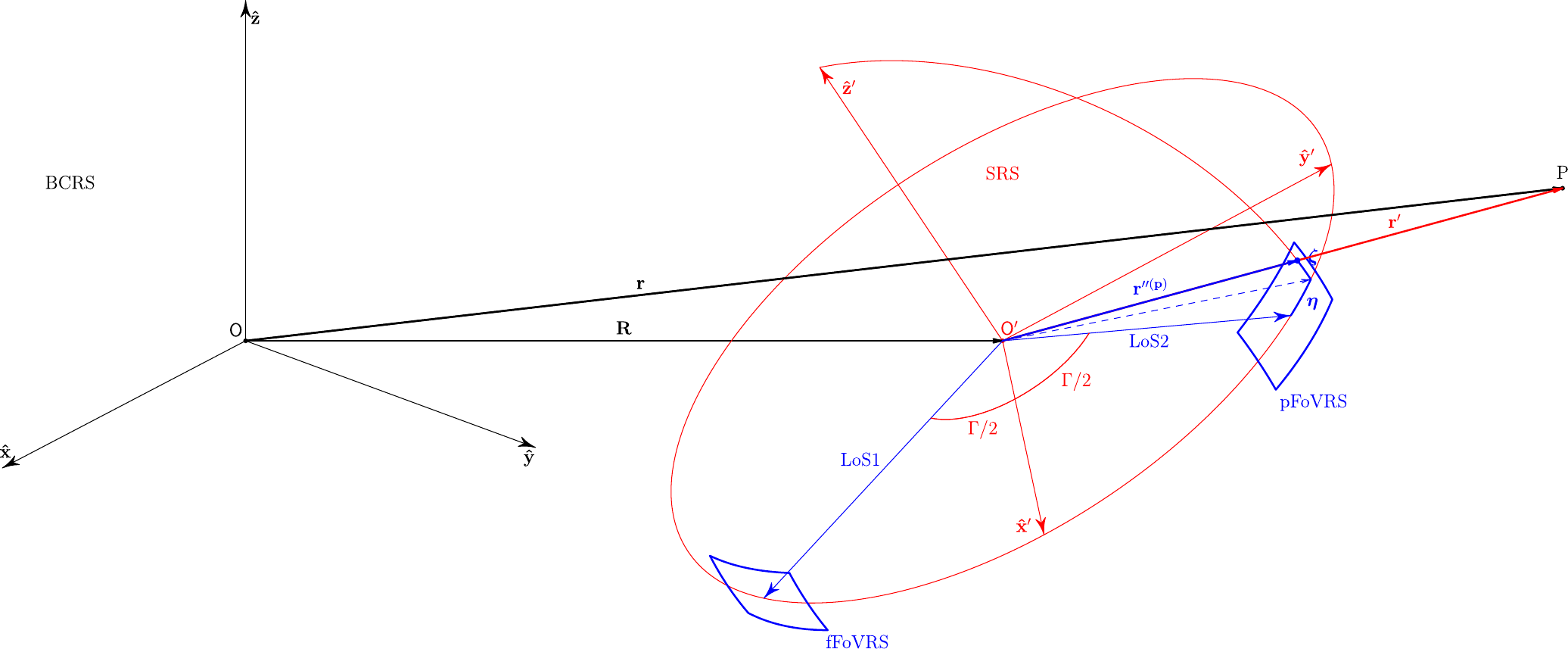}
    \caption{Representation of the reference systems used for the definition of the astrometric observable.}
    \label{fig:reference-systems}
\end{figure}

As cited in~\cite{Vecchiato_Gaia_AVU-GSR_ITADATA_2024_2025}, the model currently used for the reconstruction of the astrometric sphere in the Gaia mission is based on the direction cosines $\cos\psi_{(\hat{k},\uvect[']{r}^{(a)})}=\left(\uvect[']{e}_{l}\cdot\uvect[']{r}^{(a)}\right)$ of the direction to the source $\mathbf{r'}$ with respect to the axes of the satellite reference system (SRS, Fig.~\ref{fig:reference-systems}) $\uvect[']{e}_{\hat{l}}$, $l=(x,y,z)$. The observation equation models the angle $\phi\equiv\eta\pm\Gamma/2$ in the SRS as:
\begin{equation}
    \cos\phi=\frac{\cos\psi_{(\hat{x},\uvect[']{r}^{(a)})}}{\sqrt{1-\cos^{2}\psi_{(\hat{z},\uvect[']{r}^{(a)})}}}=
    F\left(\boldsymbol{x}^{\mathrm{S}},\boldsymbol{x}^{\mathrm{A}},\boldsymbol{x}^{\mathrm{C}}\right),
    \label{eq:abscissa}
\end{equation}
where $\boldsymbol{x}^{\mathrm{S},\mathrm{A},\mathrm{C}}$ identify the Source, Attitude, Calibration unknowns, and the measure is ultimately referred to the target Barycentric Celestial Reference System (BCRS) by considering the relations
\begin{align}
    \mathbf{r'} &= \mathbf{R}-\mathbf{r} = \left(\varpi^{-1}\cos\alpha\cos\delta-R\uvect{x}_{\mathsf{O}'},\varpi^{-1}\sin\alpha\cos\delta-R\uvect{y}_{\mathsf{O}'},\varpi^{-1}\sin\delta-R\uvect{z}_{\mathsf{O}'},\right)\label{eq:parallax}\\
    \uvect[']{r}^{(a)} &= \left[1+\frac{1}{2}\left(\frac{v_{\mathsf{O}'}}{c}\right)^{2}\left(1-\left(\uvect[']{r}\cdot\uvect{v}_\mathsf{O'}\right)^2\right)\right]^{-1}\left(1-\frac{v_\mathsf{O'}}{c}\uvect[']{r}\cdot\uvect{v}_\mathsf{O'}\right)\uvect[']{r}+\frac{v_\mathsf{O'}}{c}\uvect{v}_\mathsf{O'}\label{eq:aberration}
\end{align}
that take into account the effects that occur in the SRS due to the parallactic displacement ($\varpi$) and the aberration induced by the velocity $\uvect{v}\mathsf{O'}$ of the origin of the SRS with respect to the BCRS.

\begin{figure}
    \centering
    \includegraphics[width=\linewidth-80pt]{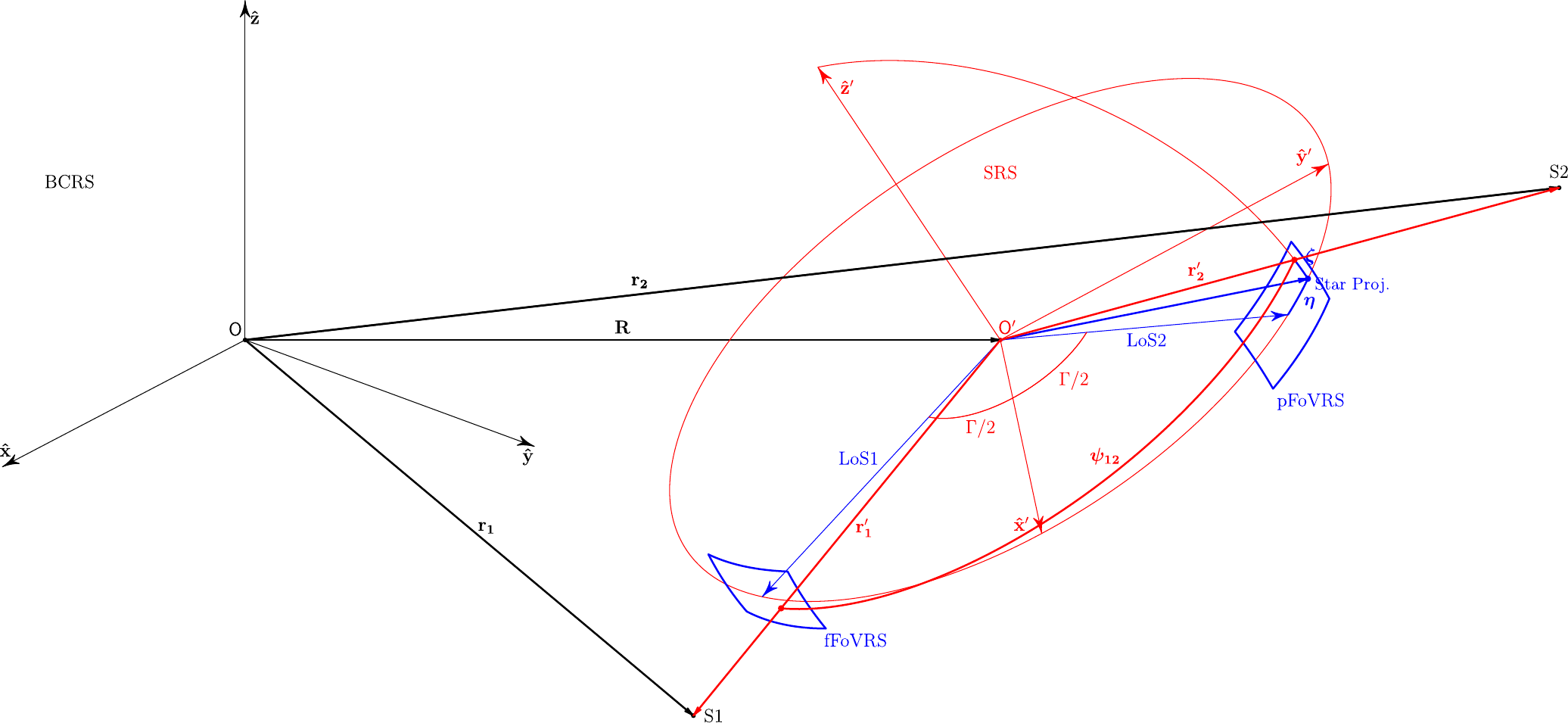}
    \caption{The arc observable.}
    \label{fig:arc-obs}
\end{figure}

From the above formulae, it is evident that the attitude parameters enter this formulation because of the triad $[\uvect[']{e}_{x},\uvect[']{e}_{y},\uvect[']{e}_{z}]$; this dependence can thus be avoided by instead considering the observable
\begin{equation}
    \cos\psi_{12} = \uvect[']{r}_1^{(a)}\cdot\uvect[']{r}_2^{(a)},
    \label{eq:scalar-product}
\end{equation}
that represents the (cosine of) the arc between sources $\mathsf{S}_1$ and $\mathsf{S}_2$ (Fig.~\ref{fig:arc-obs}). This equation has only 10 non-zero astrometric unknowns per equation, instead of the 17 or 21 astrometric-plus-attitude unknowns of the attitude-dependent one.

\section{Parallel implementations}

Equations~\eqref{eq:abscissa} and \eqref{eq:scalar-product} are highly non-linear, but knowing an initial approximation of the values of the unknowns allows us to reduce the problem to solving a system of linear equations, $A\mathbf{x}=\mathbf{b}$, via a first-order Taylor expansion of these two equations. Given the size of the problem, which for Gaia involves $\sim10^9-10^{10}$ observations and a much smaller number of unknowns ($\sim10^8$), the solution of this system is obtained by implementing a parallel version of classical iterative algorithms specialized for sparse and overdetermined cases like this.

\begin{figure}
    \centering
    \includegraphics[width=\linewidth-80pt]{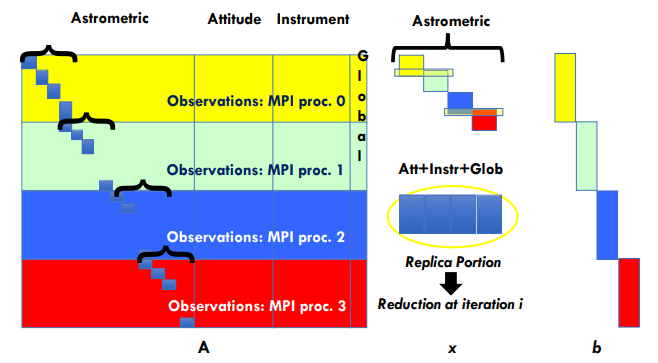}
    \caption{The memory distribution schema for the implementation of the attitude-dependent astrometric model (from \cite{2022A&C....4100660C}).}
    \label{fig:attitude-dep-memory-distr}
\end{figure}

The parallelization of the algorithm for the attitude-dependent astrometric model of Eq.~\ref{eq:abscissa} was first introduced in \cite{6269721}, and then subsequently improved and adapted to different architectures, from a Grid-MPI implementation to an OpenMP/MPI one, culminating in the present hybrid CPU/GPU implementation \cite{2022A&C....4100660C,2023PASP..135g4504C}. All these versions leverage the initial idea of distributing the larger-sized array of astrometric parameters and replicating the smaller ones. This allows us to arrange the astrometric part of the system's design matrix in a way that minimizes communication among the Processing Elements (Fig.~\ref{fig:attitude-dep-memory-distr}).

This approach cannot work in the arc-based model of Eq.~\ref{eq:scalar-product}, because in this case, the sphere reconstruction creates a grid of interconnected arcs reminiscent of the well-known mapping process used in cartography and geodesy. The parallelization of this kind of problem has been studied for a long time in the literature, as it falls within the scope of graph theory. Our preliminary attempts include the use of efficient graph-partitioning libraries like ParMETIS \cite{doi:10.1137/S1064827595287997} and PT-Scotch \cite{CHEVALIER2008318}, as well as Spectral Sparsification algorithms \cite{doi:10.1137/08074489X,doi:10.1137/090772873}; however, we plan to explore alternative solutions based on Domain-Decomposition Methods such as those described in \cite{toselli2005domain} or \cite{smith1996domain}.

\begin{acknowledgments}
  This work was supported by the Agenzia Spaziale Italiana (ASI) through contract No. 2025-10-HH.O to the Italian Istituto Nazionale di Astrofisica (INAF).
\end{acknowledgments}

\section*{Declaration on Generative AI}

During the preparation of this work, the authors used Gemini Pro for grammar and spelling check. After using these tool, the authors reviewed and edited the content as needed and take full responsibility for the publication's content. 

\bibliography{ceur}

\end{document}